\documentclass{nsr}

\usepackage{amsmath,graphicx,array}
\usepackage{dcolumn,soul}%

\usepackage{amsthm}
\usepackage[figuresright]{rotating}%
\usepackage{algorithm, algorithmicx, algpseudocode}
\usepackage{listings}%
\usepackage{hyperref}

\usepackage{newtxmath}
\usepackage{bm}
\usepackage{physics}

\usepackage{xcolor}

\allowdisplaybreaks[4]

\makeatletter
\def\uns{\ifmmode\,\else$\,$\fi}%

\makeatother

\jvol{XX}
\jnum{X}
\jyear{Year}
\doi{10.1093/nsr/XXXX}
\received{XX XX Year}
\revised{XX XX Year}
\accepted{XX XX Year}

\begin{document}
	
	\dhead{RESEARCH ARTICLE}
	
	\subhead{PHYSICS}
	
	\title{Composite fermion theory of quantum-geometry-driven fractional quantization and transition beyond Landau-level paradigm}
    
	\author{Hao Jin$^{1,2,3}$}
	
	\author{Wang Yao$^{1,2,3,*}$}

	\affil{$^1$New Cornerstone Science Lab, Department of Physics, The University of Hong Kong, Hong Kong, China}
	
	\affil{$^2$HK Institute of Quantum Science \& Technology, The University of Hong Kong, Hong Kong, China}
	
	\affil{$^3$State Key Laboratory of Optical Quantum Materials, The University of Hong Kong, Hong Kong, China}
	
	\authornote{\textbf{Corresponding author.} Email: wangyao@hku.hk}
	
	\abstract[ABSTRACT]{
		As lattice analogues of the fractional quantum Hall (FQH) effect, fractional Chern insulators (FCIs) are expected to emerge in flat bands that mimic Landau levels (LLs) in the single-particle topology and quantum geometry, which can be broadly referred to as the LL paradigm. However, recent numerical studies have identified the existence of FCIs in a diverse range of flat bands differ markedly from the Landau levels, which open the door to behaviors without a direct FQH analogue.
		Here, we show how quantum geometry governs the emergence of FCIs by formulating a composite fermion (CF) theory beyond the LL paradigm, applicable to bands with either zero or high Chern numbers and a strongly inhomogeneous quantum geometric landscape.
		Our theory reproduces the strongly non-uniform $\bm k$-space particle distribution in FCI ground states obtained from exact diagonalization, namely, carriers tend to avoid momentum space regions where the trace of quantum metric tensor peaks, a mechanism that has enabled the emergence of FCIs in $C=0$ flat bands.
		Moreover, in a $C=2$ flat band, our theory accurately reproduces the numerically observed many-body phase transition characterized by a change in the Hall conductance from $1/3$ to $2/3$. As the Bloch band topology remains unchanged, such a transition is entirely driven by variation of the quantum geometry, which can cause a topological ``band inversion'' in the CF system.
		Our results show that CF theory captures key FCI physics in bands far from the LL and ideal-Chern-band limits, providing a practical route to analyzing FCIs in flat bands beyond this regime, and to elucidating the role of quantum geometry therein.
	}
	
	

	\maketitle

	\section{Introduction}
	
	The fractional Chern insulators (FCIs) are Bloch systems exhibiting the fractional quantum Hall (FQH) effect~\cite{Tsui_FQHE_experiment,Stormer_FQHE_review} 
	without external magnetic field. 
	It was first proposed by numerical studies in lattice models~\cite{Tang_high_T_FQH,Sun_flat_band_nontrival,Neupert_FQH_zero_magnetic,Sheng_FQH_noLL,Regnault_FCI,Xiao_interface_QH}
	and recently observed in moir\'{e} materials, 
	e.g. twisted bilayer MoTe$_2$~\cite{cai2023signatures,park2023,xu2023,zeng2023} and multilayer graphene~\cite{Lu_FCI_multilayer_grphene}. 
	The FCI not only serves as a platform for exploring the novel phenomena related to electron correlations and many-body topological order, 
	but also offers a pathway toward realizing the topological quantum computing~\cite{Nayak_non-abelian_quantum-computing,Freedman_topological-quantum-computing}. 
	
	Intuitively, the FCIs are viewed as counterparts of the FQH effect in Bloch systems. 
	Building on this picture, the exploration of FCIs has started from isolated flat bands that resemble the lowest Landau levels (LLs)~\cite{Tang_high_T_FQH,Sun_flat_band_nontrival,Neupert_FQH_zero_magnetic,Sheng_FQH_noLL,Regnault_FCI,Xiao_interface_QH}. 
	They have Chern number $C=\pm 1$, weakly varying quantum geometry 
	(quantum metric tensor $\mathbb G_{\bm k}$~\cite{Roy_band_geometry} and Berry curvature $\Omega_{\bm k}$), 
	and saturate the trace inequality, known as the \emph{ideal Chern bands}~\cite{Wang_ideal_condition}. 
	Numerical studies in different band models confirm that such ideal condition favors 
	the formation of FCIs~\cite{Jackson_geometryc_stability,Bauer_stability_Hofstadter,Bauer_FCI_non_LL,Andrews_stability_non_LL}. 
	Besides the trace condition, some other criteria for LL-like Chern bands are proposed, 
	e.g. K\"{a}hler condition~\cite{Ozawa_topology_quantum_metric,Mera_Kahler_geometry} and vortexability~\cite{Ledwith_vortexability,Fujimoto_higher_vortexability}. 
    Moreover, flat Chern bands with quantum geometry reminiscent of the first Landau level (1LL) have also been explored, and numerical studies, among them~\cite{Ahn_non-abelian_FCI,Liu_generalized_LL_non-abelian,Fujimoto_higher_vortexability}, have found signatures of Moore–Read states.
    Taken together, these $\abs{C}=1$ flat-band contexts with appropriate quantum geometry can be broadly referred to as the LL paradigm.
	
	Compared to the LLs, the Bloch bands display a wealth of diversity in terms of dispersion, topology and quantum geometry, 
	offering versatile possibilities for exploring FCIs. 
	FCIs have been shown to be stabilized in some $\abs{C}=1$ Chern bands with non-ideal quantum geometry~\cite{Zhang_FCI_beyond_LLL,Fujimoto_higher_vortexability,wan_FCI_higher_vortexable,Zhang_agentic_FCI}. 
	Moreover, both theoretical~\cite{Liu_FCI_high_C,Wang_FCI_higher_C,Wang_FCI_C2,Wu_FCI_All_C} 
	and experimental~\cite{dong_observation_FCI_high_C,Li_FCI_high_C} studies indicate the existence of FCIs in high Chern bands ($\abs{C}>1$). 
	
	On the other hand, the possibilities of having flat Chern bands in realistic models are constrained by no-go theorems~\cite{Chen_flat_Chern_TB,Dubail_tensornetwork_any_dimension}. In a finite range hopping lattice, a band of exact flatness must fall into one of three categories: (i) having gapless touching where the flat band wavefunction is continuous but non-analytical~\cite{Yang_singular_FCI}, thereby band topology is definable in the critical sense~\cite{Song_topology_flat,Chen_construction_flat}; (ii) having gapless touching with discontinuous wavefunction, therefore ill-defined band topology, known as singular flat bands~\cite{Rhim_singular_flat_band,Balents_band_touching_frustrated}; (iii) a trivial flat band isolated by a gap with zero Chern number. 
	Notably, FCI states have been identified in flat bands across all three categories~\cite{Yang_singular_FCI,Yang_FCI_divergent,Lin_FCI_C0,Lu_Bosonic_FCI}, with many-body numerics revealing a common correlation between the momentum-space distribution of interacting carriers and the flat band quantum geometry. These findings point to a more essential role for quantum geometry, rather than single-particle band topology, in the emergence of FCIs. Following the discovery of FCI in the $C=0$ isolated flat band of a fluxed dice lattice~\cite{Lin_FCI_C0}, more models for trivial-band FCIs have been constructed~\cite{Liu_FCI_C0,Liu_FCI_one_band,Zhou_FCI_FL} and perspectives beyond single-particle quantum geometry have been explored, including two-body topology encoded in the interaction structure~\cite{Liu_FCI_one_band} and mixed-valence constructions~\cite{Zhou_FCI_FL}, demonstrating both the robustness and the richness of FCIs without single-particle band topology.
	
	Additionally, in the high-Chern band context, numerics have revealed a many-body phase transition between Laughlin type and Halperin-(112) type FCI upon continuously tuning the quantum geometry and/or dispersion of a $C=2$ flat band at fixed filling and interaction~\cite{Liu_FCI_C0,Song_FCI_phase_transition,Zhou_FCI_FL}.
	Taken together, these numerical findings point to a variety of possible FCI phases in Bloch systems well beyond the LL paradigm, and identify quantum geometry as crucial to their emergence and transitions. This raises the question of whether these states admit a unified understanding.
	
	In this paper, 
	we formulate a composite fermion (CF) theory that builds on the quantum mechanical approach of CFs~\cite{Shi_QMCF,Hu_CF_FCI,Jin_CF_FCI}, 
	and show that this approach applies not only to LL-like ideal Chern bands, but also to bands of either zero or high Chern number with significantly non-uniform quantum geometry. 
	Applied to three representative band models from Refs.~\cite{Lin_FCI_C0,Liu_FCI_C0}, the theory reproduces the central results from exact diagonalization (ED) calculations: 
	the fractional Hall conductance, the particle occupation in ${\bm k}$ space correlated with $\Tr\mathbb G_{\bm k}$, 
	and the many-body topological phase transition driven by the variation of quantum geometry. 
	More importantly, we offer an intuitive picture to interpret these numerical results, where the quantum geometric landscape of non-interacting particles, captured by $\Tr\mathbb G_{{\bm k}}$, translates into a dispersion correction for composite fermions. 
	Our study not only accounts for the numerical findings, but also provides guidance for the study of novel FCI states and other strong correlated systems. 
	
	\section{Quantum Mechanics Approach of CFs}
	\subsection{CF Hamiltonian}
	In this section, we outline the quantum mechanics approach of CFs for Bloch bands with \emph{any} Chern number. 
	The CF theory~\cite{Jain_CF_textbook} is originally proposed for the FQH effect. 
	By introducing fictitious particles called CFs, CF theory maps the FQH effect of the electrons to the integer quantum Hall effect of the CFs 
	and offers trial wave functions. 
	On top of the wave function theory, the quantum mechanics approach of CFs is established 
	by viewing CFs as emergent particles in an enlarged Hilbert space~\cite{Shi_QMCF}. 
	This approach provides a microscopic, self-consistent description of FQH systems 
	and has been applied to describe the FCI in the twisted bilayer MoTe$_2$~\cite{Hu_CF_FCI,Jin_CF_FCI}. 
	
	According to the dipole picture of CFs~\cite{Read_dipole_picture,Shi_QMCF}, 
	each CF consists of a physical carrier (an electron or a hole) and a bosonic vortex carrying an even number of flux quanta. 
	The carrier is confined in the partially filled flat band and the vortex is a fictitious particle confined in the Chern-Simons LL. 
	We assume that the Chern-Simons field is uniform and the vortices form a half-filled Laughlin state~\cite{Shi_QMCF}. 
	As a result, each CF state is expressed as $\ket{\psi^\text{CF}}=\sum_{{\bm k}_c,{\bm k}_v}\varphi({\bm k}_c,{\bm k}_v)\ket{{\bm k}_c}\otimes\ket{{\bm k}_v}$,
	where $\ket{{\bm k}_c}$ ($\ket{{\bm k}_v}$) is the (magnetic) Bloch state of the carrier (vortex). 
	We therefore refer to $\varphi({\bm k}_c,{\bm k}_v)$ as the CF wave function in the momentum representation.

	The (magnetic) Bloch states $\ket{{\bm k}_c}$ and $\ket{{\bm k}_v}$ are subject to quasi-periodic boundary conditions. 
	Due to the topology of the flat band, 
	the Bloch state $\ket{{\bm k}_c}$ acquires a ${\bm k}_c$-dependent phase under Brillouin zone (BZ) translations. 
	An analogous situation holds for $\ket{\bm k_v}$. 
	With a proper choice of gauge, we have
	\begin{align}
		\ket{\bm k_c+\bm b_i}&=\mathrm{e}^{\mathrm{i}\frac{C l_c^2}{2}\bm k_c\wedge\bm b_i}\ket{\bm k_c},\label{eq:ket_kc_shift}\\
		\ket{\bm k_v+\bm\beta_i}&=\mathrm{e}^{\mathrm{i}\frac{s l_v^2}{2}\bm k_v\wedge\bm\beta_i}\ket{\bm k_v},\ i=1,2,\label{eq:ket_kv_shift}
	\end{align}
	where $\bm v_1\wedge\bm v_2\equiv\bm e_z\cdot(\bm v_1\times\bm v_2)$ for any 2-dimensional vectors $\bm v_1$ and $\bm v_2$, 
	$2\pi l_c^2$ and $2\pi l_v^2$ are the areas of unit cell and Chern-Simons magnetic unit cell respectively, 
	${\bm b}_i$ and ${\bm\beta}_i$ are the basis vectors of the carrier and vortex BZ respectively, $C$ is the Chern number of carrier band 
	and $s=1(-1)$ if the Chern-Simons field has positive (negative) $z$ component.
	Provided that $\bm\beta_1\wedge\bm\beta_2=2\pi/l_v^2$, the shape of the vortex BZ is not unique. 
	Throughout this work we align it with the carrier BZ in the $\bm b_1$ direction, namely ${\bm\beta}_1={\bm b}_1$ and ${\bm\beta}_2=\qty(l_c^2/l_v^2){\bm b}_2$.
	In this study, we focus on the filling factor sequence $\nu=\nu^*/(2\nu^*+1)$ where $\nu^*\in\mathbb N_+$. 
	The condition that the carriers and vortices have equal density implies $l_c^2/l_v^2=2\nu$. 
	Eqs.~\eqref{eq:ket_kc_shift} and \eqref{eq:ket_kv_shift} are extensions of Eq.~(4) in Ref.~\cite{Jin_CF_FCI} to arbitrary Chern number and Chern-Simons field direction. 
	
	The CF eigen-energies and eigen-functions are obtained from the CF Hamiltonian. 
	For simplicity, the residual interactions between CFs are neglected. 
	One of the two CF Hamiltonians used in this study is the ``preferred charge'' Hamiltonian $\hat H^\text{PC}$~\cite{Hu_CF_FCI,Murthy_Hamiltonian_FQHE}: 
	\begin{equation}
		\hat H^\text{PC}=\epsilon_{{\bm k}_c}+\hat{\mathcal P}^\text{CF}V_b\qty({\bm z}-{\bm\eta})\hat{\mathcal P}^\text{CF}\label{eq:H_preferred_charge}
	\end{equation}
	where $\epsilon_{{\bm k}_c}$ is the carrier dispersion, $\hat{\mathcal P}^\text{CF}$ is the projection operator to the CF Hilbert space, 
	${\bm z}$ (${\bm\eta}$) is the coordinate of carrier (vortex), 
	$V_b\qty({\bm d})=-2\nu V\qty({\bm d})$ and $V\qty({\bm d})$ is the repulsive interaction between two carriers. 
	We note that $V_b\qty({\bm z}-{\bm\eta})$ is referred to as binding potential between the carrier and the vortex which creates a charge void in the electron liquid~\cite{Shi_QMCF}. 
	We may approximate $V_b\qty({\bm z}-{\bm\eta})$ as a parabolic function of $\abs{{\bm z}-{\bm\eta}}$, 
	leading to the other CF Hamiltonian used in this study which we call the ``harmonic approximated'' Hamiltonian $\hat H^\text{HA}$~\cite{Shi_QMCF,Jin_CF_FCI}:
	\begin{align}
		\hat H^\text{HA}&=\epsilon_{{\bm k}_c}+\frac{\hbar^2}{2m^*l_c^2l_v^2}\Tr\mathbb{G}_{{\bm k}_c}\notag\\
		&+\frac{\hbar^2}{2m^*l_c^2l_v^2}\qty[\qty({\mathrm i}\partial_{{\bm k}_c}+{\bm A}_{{\bm k}_c})-\qty({\mathrm i}\partial_{{\bm k}_v}+{\bm A}^{(\rm v)}_{{\bm k}_v})]^2,
		\label{eq:H_harmonic_approximated}
	\end{align}
	where $m^*$ is the effective mass of the CFs, ${\bm A}_{{\bm k}_c}$ and $\mathbb G_{{\bm k}_c}$ are the Berry connection 
	and quantum metric tensor~\cite{Roy_band_geometry} of the flat band, 
	and ${\bm A}_{{\bm k}_v}^{(\rm v)}$ is the Berry connection of the Chern-Simons LL. 
	$m^*$ can be obtained by viewing $\hat H^\text{HA}$ as an approximation to $\hat H^\text{PC}$ in the long wavelength limit~\cite{Hu_CF_FCI}. 
	Alternatively, one may treat $m^*$ as a semi-empirical parameter which is inversely proportional to the strength of interaction 
	and extract its value by fitting to numerical computations~\cite{Shi_QMCF,HLR-theory,Hu_Kohn-Sham_FQHE}. 
	We note that the method of ``Girvin–MacDonald–Platzman (GMP) operator expansion'' employed in Refs.~\cite{Hu_CF_FCI,Murthy_Hamiltonian_FCI} is not needed here. 
	Once the CF Hamiltonian is established as a linear operator in the $\qty({\bm k}_c,{\bm k}_v)$ space, 
	the CF eigen-functions can be solved through finite difference. 
	
	\subsection{CF Brillouin Zone and Hall Conductance}
	\begin{figure}[b]
		\centering
		\includegraphics[width=\linewidth]{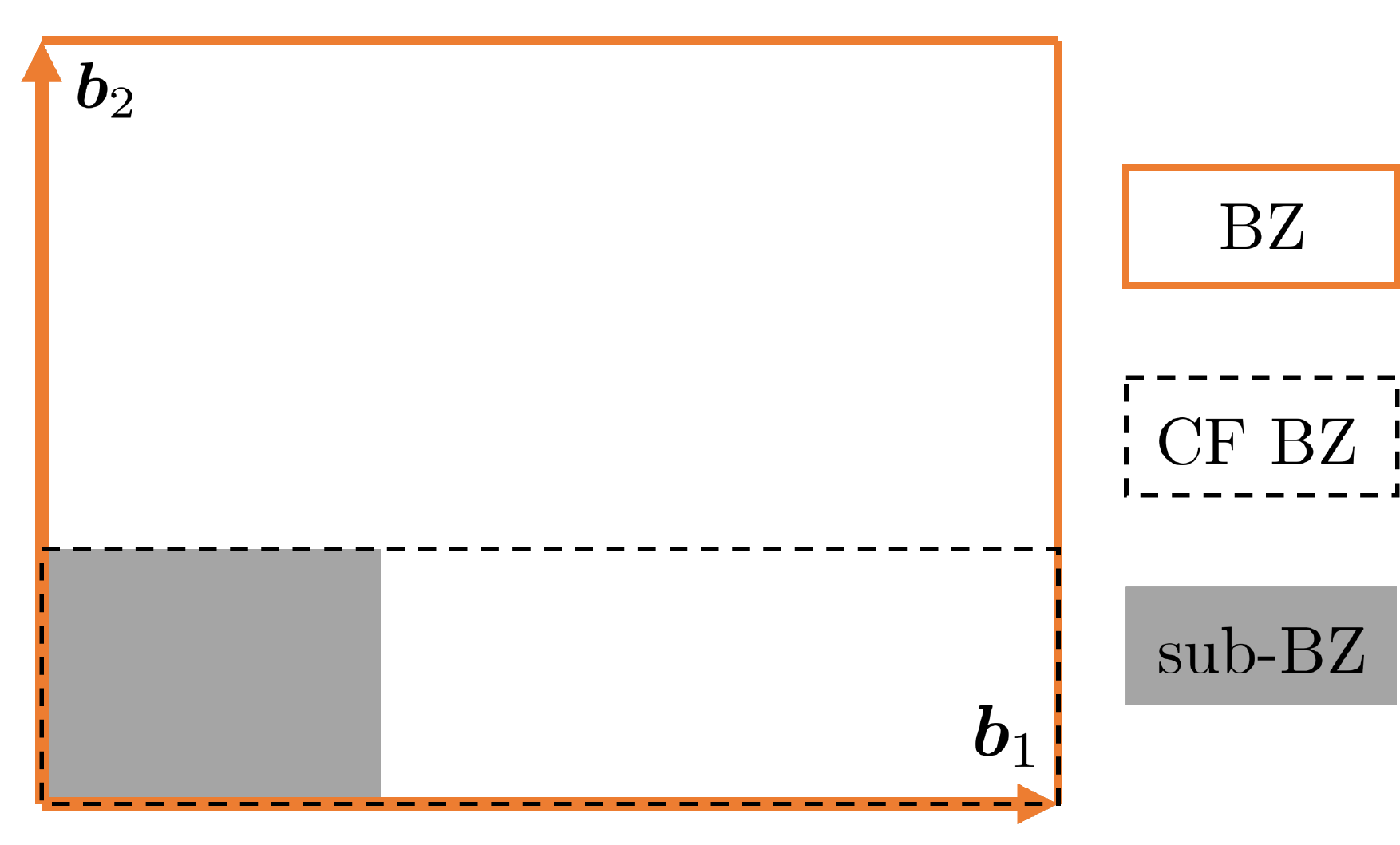}
		\caption{\textbf{Illustration of the carrier BZ, CF BZ and sub-BZ. }
			We use $\nu=1/3$ ($\nu^*=1$) as an example. The carrier BZ is represented by the orange rectangle. 
			The CF BZ is obtained by shortening the $\bm b_2$ side to its $1/3$, 
			and it contains $3$ sub-BZs which are aligned in the $\bm b_1$ direction. }
	\end{figure}
	We can identify the hidden Brillouin zone structure of CFs by analyzing the periodicity of the CF Hamiltonian. 
	Consider a new pair of variables $\qty({\bm k},{\bm p})$:
	\begin{align}
		{\bm k}_c&=\qty(2\nu^*+1){\bm k}+{\bm p},\label{eq:kc_kp}\\
		{\bm k}_v&=-2\nu^*{\bm k}-{\bm p}.\label{eq:kv_kp}
	\end{align}
	${\hbar\bm k}={\hbar\bm k}_c+\hbar{\bm k}_v$ is the center-of-mass momentum of CF, and $\hbar\bm p$ is the conjugate momentum of the relative coordinates $\bm{z}-\bm{\eta}$ in the semi-classical picture (cf. Supplemental Sec.~I). 
	The joint Bloch basis of carrier and vortex can be relabeled in terms of $\bm p$ and the CF wavevector $\bm k$, namely $\ket{\bm k,\bm p}\equiv\ket{{\bm k}_c=\qty(2\nu^*+1){\bm k}+{\bm p}}\otimes\ket{{\bm k}_v=-2\nu^*{\bm k}-{\bm p}}$. 
	From the distinct periodicity of the carrier BZ and vortex BZ (cf. Eqs.~\eqref{eq:ket_kc_shift}, \eqref{eq:ket_kv_shift}), one identifies the primitive reciprocal lattice vectors, ${\bm\chi}_1\equiv{\bm b}_1$ and ${\bm\chi}_2\equiv{\bm b}_2/(2\nu^*+1)$, for the {\it CF Brillouin zone} parameterized by $\bm k$ (see Fig.~1). 
	Likewise, $\bm p$ runs over a parameter space spanned by the primitive vectors $\bm Q_1=\bm b_1$ and $\bm Q_2=2\nu^*\bm b_2$. 
	
	The CF Hamiltonian is re-expressed in terms of the new variables $\bm{k}$ and $\bm{p}$. 
	It is easy to see that, for both $\hat H^\text{PC}$ and $\hat H^\text{HA}$, $\bm k$ is a good quantum number, since $V_b\qty({\bm z}-{\bm\eta})$ is translational invariant. This allows us to work on each diagonal block $\hat H^{\text{PC(HA)}}_{\bm k}$ labeled by this good quantum number. 
	The eigen-values and eigen-functions of $\hat H^{\text{PC(HA)}}_{\bm k}$ are denoted by $\epsilon_{n\bm k}^\text{CF}$, and,
	\begin{equation}
		\ket{n\bm k}=\sum_{\bm p}\varphi_{n\bm k}(\bm p)\ket{\bm k,\bm p}, 
	\end{equation}
	with $n$ being the band index for the so-called $\Lambda$-bands, 
	which are generalizations of the $\Lambda$-levels in the FQH effect~\cite{Jain_CF_textbook}. 
	
	Furthermore, the CF BZ is $\qty(2\nu^*+1)$-fold degenerate. 
	The system has translational symmetry characterized by operators $\hat T\qty({\bm a}_i)\equiv\hat T_c\qty({\bm a}_i)\otimes\hat T_v\qty({\bm a}_i)$, 
	where ${\bm a}_i$, $i=1,2$ are primitive lattice vectors of the unit cell, 
	and $\hat T_c$ and $\hat T_v$ are the (magnetic) translation operators of the carrier and vortex respectively. 
	Since the number of Chern-Simons flux enclosed in a unit cell equals the fraction $2\nu^*s/\qty(2\nu^*+1)$, 
	the operation of $\hat T_v\qty({\bm a}_2)$ shifts $\bm k_v$ by $s\bm\chi_1/(2\nu^*+1)$. 
	Consequently, $\hat T\qty({\bm a}_2)$ maps $\hat H^{\text{PC(HA)}}_{\bm k}$ to $\hat H^{\text{PC(HA)}}_{\bm k+{\bm\chi}_1/\qty(2\nu^*+1)}$. 
	The CF BZ is evenly divided into $2\nu^*+1$ ``sub-BZs'' along ${\bm\chi}_1$, 
	and they have identical $\Lambda$-band dispersion. See Supplemental Sec.~II.
	
	Based on the total Chern number of all occupied $\Lambda$-bands $C^\text{CF}$, 
	the fractional Hall conductance of the FCI is given by~\cite{Moller_FCI_Harper-Hofstadter,Lu_FCI_MoTe2}: 
	\begin{equation}
		\sigma_H=\frac{C^\text{CF}}{1-2sC^\text{CF}}\frac{e^2}{h}.\label{eq:Hall_CF}
	\end{equation}
	The determinations of $C^\text{CF}$ and $\sigma_H$ are shown in Supplemental Sec.~III.
	
	\subsection{Aharonov-Casher Picture}
	In analogy to the approach of Ref.~\cite{Jin_CF_FCI} for ideal Chern band, $\hat{H}_{\bm k}^{\text{HA}}$ can be transformed into an Aharonov-Casher Hamiltonian~\cite{AC_Hamiltonian} 
	by performing a gauge transformation 
	$\hat H^\text{AC}_{\bm k}\equiv {\mathrm e}^{-{\mathrm i} l^2\qty(C+s)\bm k\wedge{\bm p}/2}\hat H^\text{HA}_{\bm k}{\mathrm e}^{{\mathrm i} l^2\qty(C+s)\bm k\wedge{\bm p}/2}$:
	\begin{align}
		&\hat H^\text{AC}_{\bm k}=\frac{\hbar^2}{2m^*l_c^2l_v^2}\qty[{\mathrm i}\partial_{{\bm p}}+\mathcal A_{\bm k}\qty({\bm p})]^2+\mathcal U_{\bm k}\qty({\bm p}),\label{eq:AC_Hamiltonian}\\
		&\mathcal A_{{\bm k}}\qty({\bm p})=\frac{1}{2}\qty(Cl_c^2+sl_v^2){{\bm e}_z}\times{\bm p}+\delta{\bm A}_{{\bm k}_c},\label{eq:AC_A}\\
		&\mathcal U_{{\bm k}}\qty({\bm p})=\epsilon_{{\bm k}_c}+\frac{\hbar^2}{2m^*l_c^2l_v^2}\Tr\mathbb{G}_{{\bm k}_c},\label{eq:AC_U}
	\end{align}
	where $2\pi/l^2=\bm\chi_1\wedge\bm\chi_2$ is the area of CF BZ. 
	Here we interchangeably use the two sets of variables $({\bm k}_c,{\bm k}_v)$ and $({\bm k},{\bm p})$ in Eqs.~\eqref{eq:AC_A} and \eqref{eq:AC_U}, 
	and separate the uniform and periodic part of the Berry connection: ${\bm A}_{{\bm k}_c}=Cl_c^2{{\bm e}_z}\times{\bm k}_c/2+\delta{\bm A}_{{\bm k}_c}$. 
	Viewing $\bm p$ as an analogue of the coordinate, $\hat H^\text{AC}_{\bm k}$ exhibits the form of an Aharonov-Casher Hamiltonian. It describes a particle subject to periodic magnetic field $\nabla_{\bm p}\times\mathcal A_{{\bm k}}\qty({\bm p})$ and scalar potential $\mathcal U_{{\bm k}}\qty({\bm p})$, 
	which are modulated by the fluctuation of $\Omega_{{\bm k}_c}$ and $\Tr\mathbb G_{{\bm k}_c}$. 
	Eq.~\eqref{eq:AC_Hamiltonian} reveals the impact of quantum geometry on the CF system, 
	and offers a perspective for interpreting various numerical results. 
	
	\section{Model Computations}
	
	\subsection{Tight-Binding Fluxed Dice Lattice Model}
\begin{figure}[t]
		\centering
		\includegraphics[width=\linewidth]{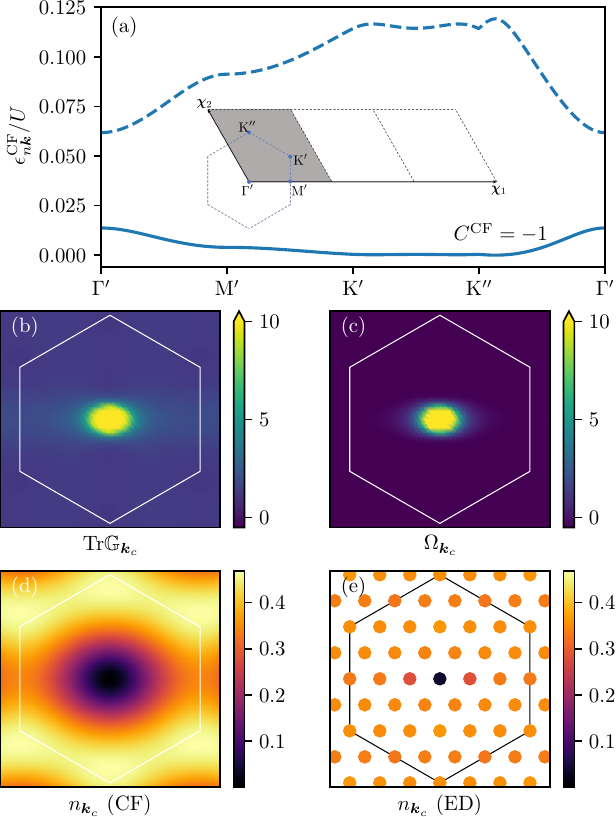}
		\caption{\textbf{$\Lambda$-bands dispersion, Bloch band quantum geometry and ${\bm k}$-space particle occupation in the $C=0$ band of dice lattice model}. 
			(a) Dispersions of the lowest two $\Lambda$-bands. 
			The solid (dashed) curve indicates occupied (empty) $\Lambda$-band, and the definitions of high-symmetry points are illustrated in the inset. 
			(b) and (c) $\Tr\mathbb G_{{\bm k}_c}$ and $\Omega_{{\bm k}_c}$ in the hole representation, respectively. Both of them are measured in units of $l_c^2$. 
			(d) Momentum space hole occupation obtained from the quantum mechanics approach of CFs, in comparison with (e) the ED result from Ref.~\cite{Lin_FCI_C0}. 
			In (b)-(e), the hexagons stand for the BZ boundaries. These results are obtained with $\eta=0.7$ and $U=0.001$. 
		}
		\label{fig:ABeta_CF}
	\end{figure}

	We apply the quantum mechanics approach of CFs to describe the FCIs in non-ideal flat bands. 
	We first focus on a dice lattice model studied in Ref.~\cite{Lin_FCI_C0}. 
	This model has anisotropic hopping parameterized by $\eta\in\qty(0,1)$ and exhibits an isolated flat band. 
	The Berry curvature $\Omega_{{\bm k}_c}$ is positive and nearly uniform across the BZ, except at $\Gamma$ point where a sharp negative peak appears, 
	leading to zero Chern number. 
	A positive $\Tr\mathbb G_{{\bm k}_c}$ peak is also present at the $\Gamma$ point 
	due to the trace inequality $\Tr\mathbb G_{{\bm k}_c}\geqslant\abs{\Omega_{{\bm k}_c}}$~\cite{Wang_ideal_condition}, see Fig.~\ref{fig:ABeta_CF}(b) and (c). 
	
	In alignment with the ED computation of Ref.~\cite{Lin_FCI_C0}, we work in the hole representation, 
	which reverses $\Omega_{{\bm k}_c}$ and yields a filling factor $\nu=1/3$. 
	To construct the CF Hamiltonian, we need to firstly specify the direction of the Chern-Simons field $s$. 
	In previous studies~\cite{Shi_QMCF,Hu_CF_FCI,Jin_CF_FCI}, the Chern-Simons field is applied to compensate the Berry flux of the flat band, 
	i.e., $s=-\text{sign}\qty(C)$, but this criterion cannot apply if $C=0$. 
	Since the ED results show that the holes keep away from the $\Gamma$ point, thereby experiencing a negative flux of $\Omega_{{\bm k}_c}$~\cite{Lin_FCI_C0}, we choose $s=1$.
	For on-site Hubbard interaction $U$, we solve the eigen-energies and eigen-functions of $\hat H^\text{HA}$. 
	We set the $m^*$ to be
	\begin{equation}
		\frac{\hbar^2}{m^*}=0.3Ul_c^2,
	\end{equation}
	which is obtained by making the replacement $e^2/4\pi\varepsilon l_c\to U$ in the effective mass formula for LL systems: 
	$\hbar^2/m^*=0.3 e^2 l_c/4\pi\varepsilon$~\cite{HLR-theory,Hu_Kohn-Sham_FQHE,Jin_CF_FCI}. 
	
	Fig.~\ref{fig:ABeta_CF}(a) shows the dispersions of the lowest two $\Lambda$-bands for $\eta=0.7$ and $U=0.001$. 
	We focus on the dispersion in one sub-BZ and the high symmetry points are indicated in the inset. 
	The $\Lambda$-band gap is $0.05U$, which is comparable to the many-body excitation gap obtained from ED~\cite{Lin_FCI_C0}. 
	It is worth noting that the gapped band structure originates from the significant non-uniformity of quantum geometry. 
	According to Eq.~\eqref{eq:AC_A}, the number of $\mathcal{{\bm A}}$-flux quanta through the parameter space of $\bm p$ is $3s$ for $C=0$ and $\nu=1/3$. 
	As the carrier band has exact flatness, in the absence of non-uniformity in the quantum geometry, each $\Lambda$-band would be threefold degenerate, 
	leading to a gapless CF system. 
	Therefore, the non-uniformity of $\Omega_{{\bm k}_c}$ and $\Tr\mathbb G_{{\bm k}_c}$ is essential for lifting the degeneracy and giving rise to a gapped CF state through Eqs.~\eqref{eq:AC_A} and \eqref{eq:AC_U}. 
	Besides, we find the Chern number of the lowest $\Lambda$-band is $C^\text{CF}=-1$. 
	This indicates the Hall conductance to be $\sigma_H=-(1/3)e^2/h$ according to Eq.~\eqref{eq:Hall_CF}, 
	which is consistent with the computation of many-body Chern number in Ref.~\cite{Lin_FCI_C0}. 
	
	We compute the momentum space hole occupation $n_{{\bm k}_c}$ through~\cite{Jin_CF_FCI}
	\begin{equation}
		n_{{\bm k}_c}=\sum_n^\text{occ}\sum_{\bm k}\abs{\varphi_{n\bm k}\qty(\bm k_c-(2\nu^*+1)\bm k)}^2,
	\end{equation}
	where $n$ runs over all occupied $\Lambda$-bands and $\bm k$ runs over all points in the CF BZ.
	While FCIs in an ideal Chern band exhibit a nearly uniform carrier occupation reminiscent of FQH states, 
	$n_{{\bm k}_c}$ of the FCI ground state in this model uniquely features a minimum close to zero at the $\Gamma$ point~\cite{Lin_FCI_C0,Lu_Bosonic_FCI}, which is well reproduced by this CF approach (see Fig.~\ref{fig:ABeta_CF}(d) and (e)). 
	From the harmonic approximated Hamiltonian, it is also clear that this strongly non-uniform carrier occupation can be attributed to the $\Tr\mathbb G_{{\bm k}_c}$-induced dispersion correction (see Eq.~\eqref{eq:H_harmonic_approximated}) 
	that keeps the holes away from the $\Gamma$ point. 
	Moreover, it validates the determination of $s$ through the sign of $\Omega_{{\bm k}_c}$ far from $\Gamma$ point. 
	We note that the non-uniform occupation may also be explained 
	through the effective dispersion induced by $\Tr\mathbb{G}_{\bm k_c}$ in the Hartree-Fock term under particle-hole transformation~\cite{Abouelkomsan_QG_induced_phase}. 
	
	\begin{figure}[t]
		\centering
		\includegraphics[width=\linewidth]{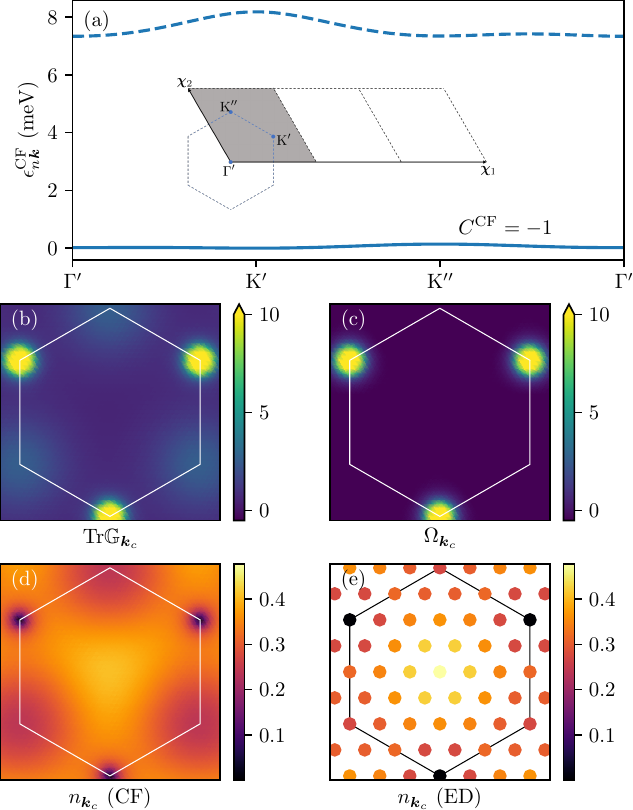}
		\caption{\textbf{$\Lambda$-bands dispersion, Bloch band quantum geometry and ${\bm k}$-space particle occupation in the $C=0$ band of twisted bilayer graphene model.} 
			(a) Dispersions of the lowest two $\Lambda$-bands. 
			The solid (dashed) curve indicates occupied (empty) $\Lambda$-band, and the definitions of high-symmetry points are illustrated in the inset. 
			(b) and (c) $\Tr\mathbb G_{{\bm k}_c}$ and $\Omega_{{\bm k}_c}$, respectively, measured in units of $l_c^2$. 
			(d) Momentum space electron occupation obtained from the quantum mechanics approach of CFs, in comparison with (e) the ED result from Ref.~\cite{Liu_FCI_C0}. 
		}
		\label{fig:TBG_CF}
	\end{figure}
	
	\subsection{Twisted Bilayer Graphene}
	Then we study the FCI in a twisted bilayer graphene system with inter-valley coupling as introduced in Ref.~\cite{Liu_FCI_C0}, which also hosts a $C=0$ flat band. 
	This flat band has similar non-uniform quantum geometry to that in the fluxed dice lattice model, 
	with peaks of $\Omega_{{\bm k}_c}$ and $\Tr\mathbb G_{{\bm k}_c}$ appearing at one corner of the moir\'e BZ, see Fig.~\ref{fig:TBG_CF}(b) and (c). 
	
	We apply CF theory to reproduce numerical results for the $\nu=1/3$ FCI in this model by solving the eigen-energies and eigen-functions of $\hat H^\text{PC}$. 
	The computed results are shown in Fig.~\ref{fig:TBG_CF}. 
	The $\Lambda$-band gap is found to be $7.20$ meV, significantly larger than the ED gap $1.47$ meV~\cite{Liu_FCI_C0}. 
	This discrepancy may be reduced by including CF interactions. 
	Nevertheless, we successfully reproduce the Hall conductance $\sigma_H=-\qty(1/3)e^2/h$, 
	and the momentum space carrier occupation agrees well with the ED calculations from Ref.~\cite{Liu_FCI_C0}, as compared in Fig.~\ref{fig:TBG_CF}(d) and (e). 
	These results are understood in the same manner as those in the dice lattice model. 
	Similar findings are obtained by solving $\hat H^\text{HA}$, as detailed in Supplemental Sec.~IV(a).
	
	\subsection{Twisted Double-Bilayer Graphene}
\begin{figure}[t]
		\centering
		\includegraphics[width=\linewidth]{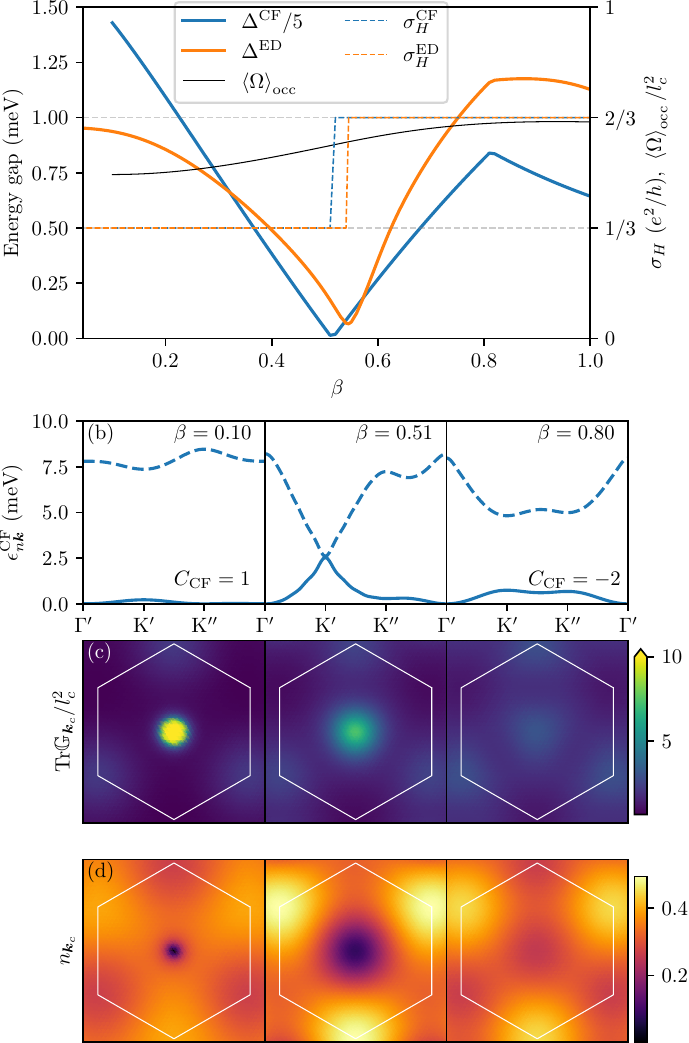}
		\caption{\textbf{Phase transition, $\Lambda$-band dispersion and quantum metric distribution in the $C=2$ band of twisted double-bilayer graphene model}.
			(a) Many-body phase transition induced by tuning $\beta$, which is reflected in the close of energy gaps and changes of $\sigma_H$. 
			The $\Lambda$-band gap $\Delta^\text{CF}$ is shown in comparison with the ED gap $\Delta^\text{ED}$ from Ref.~\cite{Liu_FCI_C0}. 
			The evolution of $\expval{\Omega}_{\text{occ}}$ with $\beta$ is also shown. 
			(b) Dispersions of $\Lambda$-bands for $\beta=0.10, 0.51, 0.80$. The definitions of high-symmetry points are the same as those in Fig.~\ref{fig:TBG_CF}. 
			The Chern numbers of occupied $\Lambda$-bands are indicated. 
			A Dirac-point-like band inversion occurs at $\beta\approx 0.51$. 
			(c)\&(d) Distributions of $\Tr\mathbb G_{{\bm k}_c}$ and electron occupation in $\bm k$ space for $\beta=0.10, 0.51, 0.80$.
		}
		\label{fig:TDBG_CF}
	\end{figure}

	Our theory can also be applied to FCI in flat bands with high Chern numbers. 
	A topological $C=2$ flat band is constructed in Ref.~\cite{Liu_FCI_C0} from the model of twisted double-bilayer graphene. 
	The uniformity of quantum geometry in a $C=2$ flat band can be tuned via a dimensionless parameter $\beta$ that comes from an interlayer coupling~\cite{Liu_FCI_C0}.
	For small $\beta$ (e.g. $\beta=0.1$), there is a sharp $\Tr\mathbb G_{{\bm k}_c}$ peak at the BZ center. 
	With increasing $\beta$, the peak smears, the non-uniformity of quantum geometry diminishes 
	and the maximum of $\Tr\mathbb G_{{\bm k}_c}$ shifts to one of the inequivalent BZ corners, see Fig.~\ref{fig:TDBG_CF}(c). At filling $\nu=1/3$ of this band, upon tuning $\beta$ with interaction fixed, 
	ED calculations in Ref.~\cite{Liu_FCI_C0} have revealed a many-body phase transition between Laughlin type and Halperin-(112)
	type FCI.
	
	To investigate how the variation of quantum geometry affects the $\nu=1/3$ FCI, 
	we solve $\hat H^\text{PC}$ for $\beta$ ranging from $0.1$ to $1.0$. 
	As shown in Fig.~\ref{fig:TDBG_CF}(a), our theory indicates that the system undergoes a many-body phase transition signaled by the change of $\sigma_H$. 
	It is attributed to the topological $\Lambda$-band inversion of the CF system shown in Fig.~\ref{fig:TDBG_CF}(b). 
	With increasing $\beta$, the gap between the lowest two $\Lambda$-bands closes at $\mathrm K'$ point in the CF BZ, 
	leading to $\Lambda$-band inversions and change of $C^\text{CF}$. 
	We note that since the CF BZ contains $3$ sub-BZs which have the same $\Lambda$-band dispersion at $\nu=1/3$, 
	there are $3$ equivalent band touching points in the CF BZ. 
	Consequently, the change of $C^\text{CF}$ is expected to be a multiple of $3$. 
	By solving the CF eigen-functions, $C^\text{CF}$ is identified to be $1$ and $-2$ for $\beta<0.51$ and $\beta> 0.51$, respectively. 
	According to Eq.~\eqref{eq:Hall_CF}, $\sigma_H$ changes from $(1/3)e^2/h$ to $(2/3)e^2/h$ when $\beta$ exceeds $0.51$. 
	The value of $\sigma_H$ is consistent with the ED results at both sides of the phase boundary. 
	Furthermore, the CF theory indicates a phase boundary ($\beta\approx 0.51$) close to that obtained from ED in Ref.~\cite{Liu_FCI_C0} ($\beta\approx0.55$), 
	see Fig.~\ref{fig:TDBG_CF}(a). 
	
	The phase transition is understood within the Aharonov-Casher picture. 
	Upon increasing $\beta$, $\mathcal U_{{\bm k}}\qty({\bm p})$ evolves in sync with $\Tr\mathbb G_{{\bm k}_c}$ according to Eq.~\eqref{eq:AC_U}, 
	which drives the $\Lambda$-band inversion and results in the topological phase transition of the CF system. 
	For $\beta\lesssim 0.51$, the particle occupation $n_{{\bm k}_c}$ obtained from the CF theory exhibits the same feature as that in the dice lattice model and twisted bilayer graphene model, 
	i.e. particles tend to avoid the peaks of $\Tr\mathbb G_{{\bm k}_c}$, as shown in Fig.~\ref{fig:TDBG_CF}(d). 
	The many-body phase transition can also be identified by solving $\hat H^\text{HA}$, 
	but the phase boundary is at $\beta\approx 0.31$, as detailed in Supplemental Sec.~IV(b). 
	Since $\mathcal U_{{\bm k}}\qty({\bm p})$ relies on the band dispersion $\epsilon_{{\bm k}_c}$ as well as $\Tr\mathbb{G}_{{\bm k}_c}$, 
	the phase transition may also be triggered by tuning $\epsilon_{{\bm k}_c}$. 
	This provides a possible approach for understanding the numerical results of dispersion-induced phase transition in Refs.~\cite{Lu_FCI_SF,Wang_FQH_SF}.
	
	The nature of the phases on both sides of the transition can be further analyzed, by constructing an effective Chern-Simons theory based on this CF framework~\cite{Wen_classification_matrix,Wen_topological_order_FQHE}. 
	Using the two inputs, the values of $C^\text{CF}$ and the direction of Chern-Simons field, we find that
	the $K$ matrix and $q$ vector in the Chern-Simons theory are identical to those of the Laughlin $1/3$ state~\cite{Wen_classification_matrix} and Halperin-(112) state~\cite{McDonald_phase_transition2/3}, respectively, for the two phases. 
	This is consistent with the analysis based on the particle-cut entanglement spectrum from ED calculations~\cite{Liu_FCI_C0}.
	
	Interestingly, the many-body phase transition is apparently captured by a single-body quantity. 
	We define the $n_{{\bm k}_c}$-weighted Berry curvature~\cite{Yang_FCI_divergent}
	$\expval{\Omega}_{\text{occ}}\equiv(1/N_{{\bm k}_c})\sum_{{\bm k}_c}n_{{\bm k}_c}\Omega_{{\bm k}_c}$ where $N_{{\bm k}_c}$ is the number of ${\bm k}_c$ points. 
	This quantity measures the average Berry curvature felt by the carriers, 
	and reflects the anomalous Hall conductance in a weakly interacting system. 
	As shown in Fig.~\ref{fig:TDBG_CF}(a), the trend of $\expval{\Omega}_{\text{occ}}$ agrees with 
	the change of $\sigma_H$ from $(1/3)e^2/h$ to $(2/3)e^2/h$. 
	Despite the strong correlated nature of the FCI, 
	$\expval{\Omega}_{\text{occ}}$ may serve as an indicator of $\sigma_H$. 
	
	\section{Discussion}
	In this study, we model the CF system using two CF Hamiltonians: $\hat H^\text{PC}$ and $\hat H^\text{HA}$. 
	When applied to the continuous models (twisted bilayer, double bilayer graphene) in Ref.~\cite{Liu_FCI_C0}, 
	the results given by the two Hamiltonians are qualitatively consistent. 
	The carrier distribution and phase transition predicted by the ``preferred charge'' Hamiltonian $\hat H^\text{PC}$ agree with the numerical computations better. 
	We attribute this to $\hat H^\text{PC}$ containing the anharmonic and anisotropic parts of the CF binding energy~\cite{Jin_CF_FCI}. 
	However, the foundation of $\hat H^\text{PC}$---the operation of preferred charge substitution~\cite{Murthy_Hamiltonian_FQHE}---
	cannot be applied to discrete lattice models directly. 
	For this reason, we use $\hat H^\text{HA}$ as a semi-empirical model of the CFs in the lattice model proposed by Ref.~\cite{Lin_FCI_C0}. 
	A better way to construct CF Hamiltonian for discrete lattice models is left for future investigation. 
	
	In flat band systems, with kinetic energy suppressed, the quantum geometry {becomes the dominant single-particle property for interplay with interaction
	in determining the many-body correlation}. 
	Beyond the qualitative relation between $n_{\bm k}$ and $\Tr\mathbb G_{\bm k}$ established for Abelian FCIs in this study, 
	similar quantum geometric modulations are expected to arise in other strong correlated systems. 
	Therefore, exploring phase transitions induced by quantum geometry would also be a worthwhile avenue for future research.

	\appendix
	
	\section{Supplementary Data}
	Supplementary data are available at \emph{NSR} online. 
	\section{Acknowledgments}
	The authors thank Z. Lin and H. Lu for helpful discussions and sharing the data associated with Ref.~\cite{Lin_FCI_C0}, 
	and H. Liu for sharing data associated with Ref.~\cite{Liu_FCI_C0}. 
	\section{Funding}
	The work is supported by the National Natural Science Foundation of China (no. 12425406), the Research Grant Council of Hong Kong (AoE/P-701/20 and HKU SRFS21227S05), and the New Cornerstone Science Foundation.

	\bibliographystyle{nsr}
	\bibliography{ref}
	
\end{document}